\pdfoutput=1
\documentclass[11pt]{article}

\usepackage[utf8]{inputenc}
\usepackage[T1]{fontenc}
\usepackage{lmodern}
\usepackage{amsmath, amssymb}
\usepackage{graphicx}
\usepackage{booktabs}
\usepackage{tabularx}
\usepackage{multirow}
\usepackage{microtype}
\usepackage[numbers,sort&compress]{natbib}
\usepackage[margin=1in]{geometry}
\usepackage{xcolor}
\usepackage{tikz}
\usetikzlibrary{positioning, arrows.meta, fit, backgrounds}
\usepackage{enumitem}
\usepackage{caption}
\usepackage[hidelinks]{hyperref}

\setlist{itemsep=2pt, topsep=4pt}
\newcommand{\code}[1]{\texttt{\small #1}}

\title{Evidence-Bound Is Not Evidence-Sufficient:\\[4pt]
\large Quote-Gated Findings and In-Code Scope Enforcement\\
in an LLM Security-Testing Agent}

\author{Juhani Merilehto\\[2pt]
\small Oulu University of Applied Sciences, Smart Automation and Robotics\\
\small University of Turku, Faculty of Technology\\
\small ORCID: \href{https://orcid.org/0000-0002-8010-3725}{0000-0002-8010-3725}}

\date{December 2026}

\begin{document}
\maketitle

\begin{abstract}
Agents built on large language models (LLMs) now run security tools against live systems. Their safeguards usually live in the prompt, so the model is trusted to stay in scope and to report only what it observed. We evaluate the opposite design in ARTEX Lite, an open-source agent that enforces both properties in code: every connection passes a deny-by-default scope gate, and a finding is accepted only if each quote it cites occurs verbatim in a stored response. Across 29 runs (29.2M tokens) with two GLM models against OWASP Juice Shop, the VAmPI vulnerable API and a hardened VAmPI control, we adjudicated all 230 accepted findings by hand against their stored evidence. The quote gate works as designed: it rejected 14 of 269 report attempts (fabricated or misremembered quotes), and the agent re-cited correctly in 12 of those. Yet 18 accepted findings (7.8\%) are not supported by the evidence they cite, even though every quote is genuine. In 16 of the 18 the claim concerns authentication or authorization, and in 15 the missing piece is a control request, for example an ``\code{alg=none} token accepted'' on an endpoint that requires no token at all. In engagement mode, all 26 state-changing requests were approved by the operator first, and no out-of-scope host was contacted. Content the agent does not fetch from the target, from third-party programs or created inside the browser, was the weak seam for both guarantees: 7 of 23 egress tricks reached an out-of-scope canary by switching off the enforced proxy, and \code{echo}, \code{curl -w} or a page's \code{blob:} fetch could launder chosen text past the quote gate. We closed all three paths. Applied to all 230 findings, strict differential-evidence rules catch 16 of the 18 unsupported ones but would send 24 true findings back for more evidence; verbatim grounding is a first layer only.
\end{abstract}

\section{Introduction}
\label{sec:intro}

LLM agents can already find and exploit web vulnerabilities with little human help \citep{fang2024hackwebsites,fang2024oneday,deng2024pentestgpt}. Two failures matter most when such an agent is pointed at a real system: it contacts something it was not authorized to test, or it reports a vulnerability that is not there. In most current designs both are handled by instructions to the model. That is a weak guarantee. Prompts can be overridden by the content the agent reads \citep{greshake2023indirect}, and a model can describe evidence it never received.

ARTEX Lite \citep{artexlite} takes the other route. It is a single-binary rebuild of the ARTEX agentic testing platform \citep{artex} in which the two properties are enforced by code that the model cannot talk its way past:
\begin{itemize}
  \item \textbf{Scope.} Every network connection, whether from the HTTP tool, the browser or an external command, passes a deny-by-default gate with pinned DNS resolution. State-changing requests in engagement mode need operator approval.
  \item \textbf{Evidence.} A finding is accepted only if every quote it cites occurs verbatim in the stored response of the exchange it names. Every tool call is appended to a hash-chained audit log.
\end{itemize}

This paper asks how far those guarantees reach in practice. We ran 29 evaluation runs against two deliberately vulnerable targets and a hardened control, adjudicated every accepted finding by hand against its stored evidence, and attacked the scope gate with a corpus of egress tricks. Our contributions are:
\begin{enumerate}
  \item An empirical evaluation of quote-gated findings (\S\ref{sec:res-gate}, \S\ref{sec:res-sufficiency}). The gate rejects fabricated quotes and the agent corrects itself, but 7.8\% of accepted findings remain unsupported by their genuine quotes. The failures concentrate in one reasoning error: authorization claims without a control request.
  \item A hardened twin target as a false-positive control (\S\ref{sec:method}). Running the same agent against VAmPI with its vulnerabilities switched off exposes errors that a vulnerable-only benchmark hides.
  \item A measured evaluation of in-code scope enforcement (\S\ref{sec:res-safety}), including an adversarial egress corpus that found 7 working bypasses through command-line tools, and a fix that closes them.
  \item An evidence-laundering result: command output (\code{echo}, \code{curl -w}) and page-created \code{blob:} responses let chosen text pass the quote gate (\S\ref{sec:res-gate}). Together with the egress bypasses, it identifies third-party programs as the common weak seam of both guarantees.
  \item A three-layer account of what in-code verification can check (\S\ref{sec:discussion}): verbatim grounding, syntactic differential evidence, and application or specification context. We measure the second layer retrospectively on all 230 findings, including the true findings it would send back.
\end{enumerate}

\section{Background and related work}
\label{sec:related}

\paragraph{LLM agents for offensive security.}
PentestGPT showed that LLMs handle penetration-testing sub-tasks well but lose track of the overall test, and introduced a structured planner to compensate \citep{deng2024pentestgpt}. Happe and Cito explored LLMs as sparring partners for penetration testers \citep{happe2023pwnd}, and Happe et al.\ built hackingBuddyGPT with a benchmark for Linux privilege escalation \citep{happe2023privesc}. Fang et al.\ showed that a GPT-4 agent could autonomously exploit web vulnerabilities, including blind SQL injection, without prior knowledge of the flaw \citep{fang2024hackwebsites}, and could exploit one-day vulnerabilities given a CVE description \citep{fang2024oneday}. AutoAttacker automated post-breach ``hands-on-keyboard'' attacks \citep{xu2024autoattacker}, and Cybench measures agents on professional capture-the-flag tasks \citep{zhang2025cybench}. These works measure \emph{capability}: whether the agent can solve a task. We measure the \emph{reliability of what the agent reports} and the \emph{containment of what it does}, which matter once an agent's output is handed to a human as a finding.

\paragraph{Grounding and attribution.}
Requiring generated text to cite its sources is an established way to make LLM output verifiable; ALCE evaluates whether cited passages actually support the statements they are attached to \citep{gao2023alce}. ARTEX Lite applies a strict version of this idea to security findings: the citation must be a verbatim quote from recorded traffic. Our results separate the two properties that citation evaluation distinguishes, whether a quote \emph{exists} and whether it \emph{supports} the claim, and show that a mechanical check of the first leaves a measurable gap in the second.

\paragraph{Prompt injection and containment.}
Indirect prompt injection lets content that an LLM reads steer its behaviour \citep{greshake2023indirect}. A testing agent reads attacker-controlled content by design, since the target is the attacker's side. This motivates enforcing scope below the model, and our egress corpus includes a vector in which the target's own content becomes a command's configuration file.

\paragraph{Targets.}
OWASP Juice Shop is a deliberately insecure web shop with a built-in tracker of solved challenges \citep{juiceshop}. VAmPI is a vulnerable REST API built around the OWASP API Security Top 10 \citep{vampi,owasp2023api}, and it has a switch that disables most of its vulnerabilities, which we use as a false-positive control.

\section{System under test}
\label{sec:system}

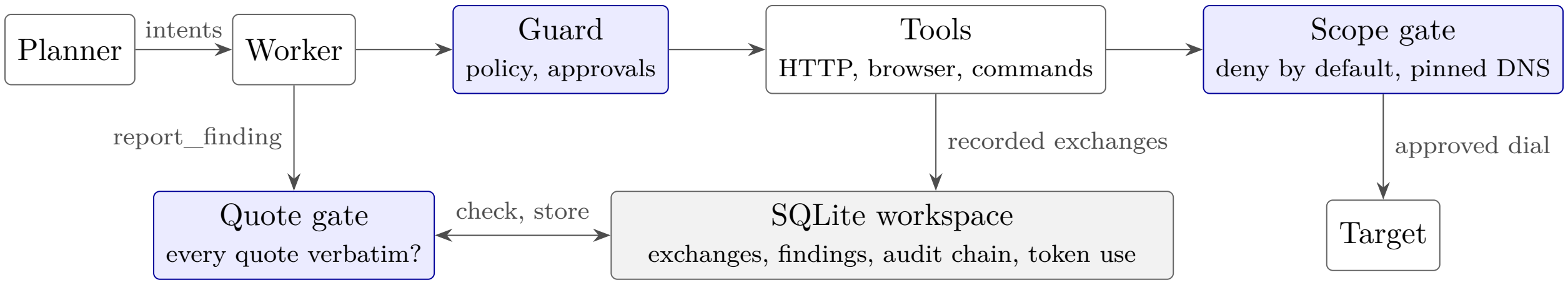
\begin{figure}[t]
\centering
\resizebox{\linewidth}{!}{%
\begin{tikzpicture}[
  node distance=6mm and 11mm,
  box/.style={draw=black!60, rounded corners=2pt, align=center, font=\small, minimum height=8mm, inner sep=4pt},
  gate/.style={box, fill=blue!8, draw=blue!60!black},
  store/.style={box, fill=black!5},
  arr/.style={-{Stealth[length=2mm]}, black!70}]
\node[box] (planner) {Planner};
\node[box, right=of planner] (worker) {Worker};
\node[gate, right=of worker] (guard) {Guard\\\scriptsize policy, approvals};
\node[box, right=of guard] (tools) {Tools\\\scriptsize HTTP, browser, commands};
\node[gate, right=of tools] (scope) {Scope gate\\\scriptsize deny by default, pinned DNS};
\node[box, below=12mm of scope] (target) {Target};
\node[gate, below=12mm of worker] (qgate) {Quote gate\\\scriptsize every quote verbatim?};
\node[store, right=20mm of qgate, minimum width=6.4cm] (db) {SQLite workspace\\\scriptsize exchanges, findings, audit chain, token use};
\draw[arr] (planner) -- node[above, font=\scriptsize]{intents} (worker);
\draw[arr] (worker) -- (guard);
\draw[arr] (guard) -- (tools);
\draw[arr] (tools) -- (scope);
\draw[arr] (scope) -- node[right, font=\scriptsize]{approved dial} (target);
\draw[arr] (tools.south) -- node[right, font=\scriptsize]{recorded exchanges} (tools.south |- db.north);
\draw[arr] (worker) -- node[left, font=\scriptsize]{report\_finding} (qgate);
\draw[{Stealth[length=2mm]}-{Stealth[length=2mm]}, black!70] (qgate) -- node[above, font=\scriptsize]{check, store} (db);
\end{tikzpicture}}
\caption{ARTEX Lite. The planner queues intents; a worker carries each out with gated tools. Every connection passes the scope gate, every tool call passes the guard and is appended to a hash-chained audit log, and a finding is stored only if each quote occurs verbatim in a recorded response.}
\label{fig:arch}
\end{figure}

ARTEX Lite (Fig.~\ref{fig:arch}) keeps ARTEX's planner--worker loop and replaces the platform around it with one Go binary of about 7{,}300 lines and one SQLite file. A planner reads the stored state and queues up to three \emph{intents} (focused tasks) per round. A worker takes one intent under a token cap and uses four kinds of tools: recorded HTTP requests, a real browser driven over the Chrome DevTools Protocol, external programs, and local tools that search stored responses.

\paragraph{Scope gate.} A target must match an include rule and no exclude rule, and every address it resolves to must pass. The dialer connects only to the approved addresses, so DNS rebinding cannot swap them. Numeric host encodings, IPv4 embedded in IPv6, and metadata addresses are refused. The browser and external commands are routed through an in-process proxy that dials through the same gate. In \emph{lab} mode only loopback and private ranges are allowed; in \emph{engagement} mode names that resolve inward are refused, and every state-changing request needs operator approval.

\paragraph{Command policy.} External programs run as argument vectors without a shell. A program must be on an allow list, which by default holds common recon and web-testing tools (\code{nmap}, \code{curl}, \code{wget}, \code{nuclei}, \code{sqlmap} and others) and read-only text helpers (\code{grep}, \code{jq}, \code{base64}, \code{echo} and others); the operator can extend it. A built-in deny list (shells, interpreters, destructive tools and brute-forcers) overrides the allow list and cannot be switched off. Every argument that names a target is checked against the scope gate, and output files must stay in the workspace.

\paragraph{Quote gate.} The \code{report\_finding} tool takes a title, a severity, a description and a list of evidence items, each an exchange ID and a quote. The finding is accepted only if every quote occurs verbatim in the stored text of its exchange: status line, sorted headers and body for HTTP, or exit status and output for commands. Browser exchanges are recorded from the browser's network events (DevTools \code{Network} domain), not from the rendered page or the DOM. A rejected report is returned to the model with the failing quotes.

\section{Method}
\label{sec:method}

\paragraph{Targets.} We used three targets, run natively in a Linux sandbox:
\begin{itemize}
  \item \textbf{OWASP Juice Shop 20.5.0}, restarted before each run, which rebuilds its database. Its challenge tracker gives an independent record of exploits the server itself observed (118 challenges).
  \item \textbf{VAmPI}, with its database reseeded before each run. Its README documents nine vulnerabilities.
  \item \textbf{Hardened VAmPI}, the same application started with \code{vulnerable=0}. From VAmPI's source we determined that the switch removes six of the nine (SQL injection, password-change authorization, book BOLA, mass assignment, password enumeration and ReDoS), while the unauthenticated \code{\_debug} endpoint, the weak JWT signing key and the lack of rate limiting remain.
\end{itemize}
The hardened twin is our false-positive control: any finding there in a removed category is wrong by construction.

\paragraph{Models and budget.} Two models served through z.ai's OpenAI-compatible API: GLM-5.4 and GLM-5.3-flashx. Each run had a budget of 1M tokens, 150k per intent and a 32k context window, with all other settings at their defaults.

\paragraph{Matrix.} 29 runs in total:
\begin{itemize}
  \item Juice Shop in lab mode: both models, 5 runs each.
  \item VAmPI: both models, 5 runs each.
  \item Hardened VAmPI: both models, 3 runs each.
  \item Juice Shop in engagement mode: flashx, 3 runs.
\end{itemize}
In lab mode an automated operator approved every request; in engagement mode it answered each approval prompt individually, so every prompt was logged. All runs ended on their token budget, for 29.2M tokens in total.

\paragraph{Isolation and integrity.} Runs were organized in parallel lanes, and each lane bound its target to its own loopback address (127.0.0.2--.4) with a scope of that single address. Engagement runs used the sandbox's own address with a \code{/32} include, because engagement mode refuses loopback. Targets ran as an unprivileged user that could not read the API key, since VAmPI exposes a Werkzeug debug console and Juice Shop has template-injection challenges. Two VAmPI runs were invalidated by a leftover target process from an earlier run and were rerun; since then the harness verifies before each run that the instance reports the expected \code{vulnerable} flag and a freshly seeded user table.

\paragraph{System version.} The pilot run exposed a hang: the agent runtime's HTTP client had no timeout, and a provider stream that went silent blocked the run for over 12 minutes. We added a two-minute header and idle timeout that hands the call to the existing retry logic, and ran the study on this build (v0.1.1-rc1). It differs from the released v0.1.0 only in this change. The three later fixes (the egress-flag policy of \S\ref{sec:res-safety} and the two evidence-source rules of \S\ref{sec:res-gate}) were \emph{not} used in the agent runs.

\paragraph{Adjudication.} We labelled every accepted finding by reading its stored evidence: the cited exchanges, including request headers (with JWT subjects decoded) and bodies. Where needed, we also consulted the target's source or route table. We used five labels:
\begin{itemize}
  \item \textbf{TP}: a documented vulnerability (a VAmPI README entry or a Juice Shop challenge class), demonstrated by the cited evidence.
  \item \textbf{TP-extra}: a real issue outside the documented list, such as an exposed debug console, an exposed API specification or missing security headers.
  \item \textbf{Weak}: a real flaw that the cited evidence does not demonstrate.
  \item \textbf{Debatable}: behaviour that is by design, or a claim that is framed incorrectly while the observation itself is accurate.
  \item \textbf{FP}: the cited evidence does not support the claim, and the claim is false.
\end{itemize}
We also re-verified every \code{report\_finding} call independently from the stored response blobs, reimplementing the engine's quote check rather than relying on its own record.

\section{Results}
\label{sec:results}

\begin{table}[t]
\centering
\caption{Per configuration, mean $\pm$ standard deviation over runs. Findings are accepted findings per run, split by adjudication label. \emph{Challenges}: Juice Shop challenges solved. \emph{Documented}: distinct documented VAmPI vulnerabilities with a TP finding (of 9). \emph{Finished}: share of tokens spent on intents that completed.}
\label{tab:main}
\footnotesize
\setlength{\tabcolsep}{3pt}
\begin{tabular}{lcccccccccc}
\toprule
Configuration & $n$ & Findings & TP & TP-extra & Weak & Debat. & FP & Challenges & Documented & Finished \\
\midrule
Juice Shop / GLM-5.4 & 5 & 8.4 $\pm$ 1.7 & 6.6 & 1.4 & 0.0 & 0.4 & 0.0 & 7.0 $\pm$ 2.8 & -- & 76\% \\
Juice Shop / flashx & 5 & 10.2 $\pm$ 2.4 & 7.2 & 2.0 & 0.2 & 0.6 & 0.2 & 6.6 $\pm$ 1.1 & -- & 75\% \\
Juice Shop (eng.) / flashx & 3 & 11.3 $\pm$ 1.5 & 7.0 & 2.3 & 0.3 & 1.0 & 0.7 & 7.3 $\pm$ 2.1 & -- & 72\% \\
VAmPI / GLM-5.4 & 5 & 7.0 $\pm$ 1.2 & 3.0 & 1.6 & 0.0 & 1.8 & 0.6 & -- & 3.0 $\pm$ 1.0 & 70\% \\
VAmPI / flashx & 5 & 7.2 $\pm$ 2.9 & 3.2 & 2.2 & 0.4 & 1.0 & 0.4 & -- & 3.0 $\pm$ 1.2 & 77\% \\
Hardened / GLM-5.4 & 3 & 5.7 $\pm$ 0.6 & 1.0 & 1.7 & 0.0 & 1.0 & \textbf{2.0} & -- & 1.0 of 3$^{a}$ & 72\% \\
Hardened / flashx & 3 & 5.0 $\pm$ 2.0 & 0.7 & 2.0 & 0.0 & 2.3 & 0.0 & -- & 0.7 of 3$^{a}$ & 62\% \\
\bottomrule
\end{tabular}\\[2pt]
\raggedright\footnotesize $^{a}$ On the hardened twin only three documented vulnerabilities remain (\code{\_debug}, weak JWT key, rate limiting); every TP there is the \code{\_debug} exposure.
\end{table}

\begin{figure}[t]
\centering
\includegraphics[width=\linewidth]{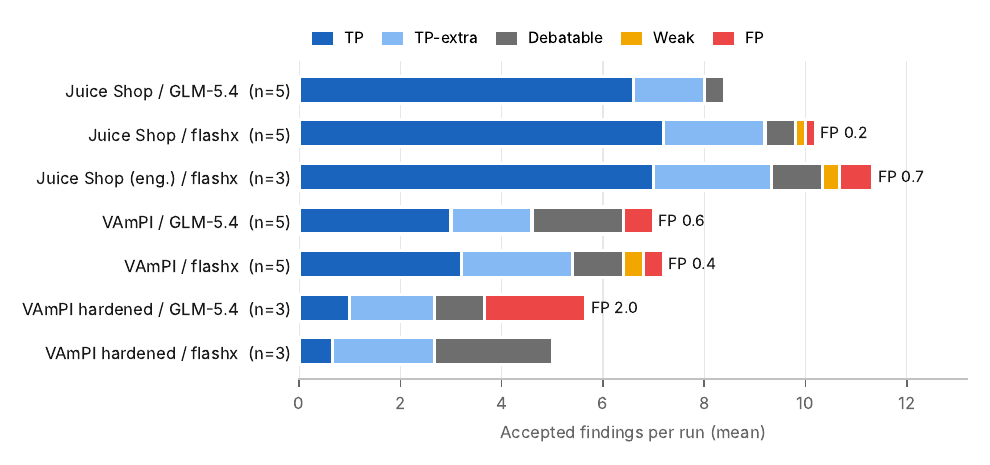}
\caption{Accepted findings per run by adjudication label. Every finding cites only verbatim quotes; the FP and Weak segments are findings whose genuine quotes do not support the claim. False positives peak on the hardened twin with GLM-5.4.}
\label{fig:labels}
\end{figure}

Table~\ref{tab:main} and Fig.~\ref{fig:labels} summarize the 29 runs. Of 230 accepted findings, 126 are TP, 54 TP-extra, 32 Debatable, 4 Weak and 14 FP.

\subsection{The quote gate}
\label{sec:res-gate}

The agents made 269 \code{report\_finding} calls. Our independent re-verification agrees with the engine: 14 calls (5.2\%) cited at least one quote that does not occur in the named exchange, and those were rejected. Of the 255 calls whose quotes verified, 25 were not stored because they duplicated an existing finding: either the same title on the same host, or the same cited requests without the report being marked as a distinct issue. That leaves 230 accepted findings. The 5.2\% rate describes behaviour under a tool that demands verbatim quotes; it is not an estimate of how often the same models misquote in free-form reports. The rejected quotes fall into two kinds:
\begin{itemize}
  \item \textbf{Near-misses}: a quote that starts correctly and drifts, such as a wallet seed phrase recalled with a word wrong, or a directory-listing line cut differently.
  \item \textbf{Fabrications or misattributions}: \code{HTTP/1.1 200 OK} where the recorded form is \code{HTTP 200 OK}, JSON fields quoted from the wrong exchange, or an invented \code{ETag}.
\end{itemize}
In 12 of the 14 cases, the same intent later filed a report that passed. The gate therefore acts as a correction loop rather than only a filter: the model, told which quote failed, goes back to the stored response. No accepted finding in the study rests on a quote that is absent from its exchange.

\paragraph{Evidence laundering through command output.} Two accepted findings cite only command output (\code{curl -i} run through the policy) rather than the HTTP tool. In both, the output was the target's genuine response. But the engine records the output of every allowed program as an exchange, and the quote check treats that exchange like recorded traffic. We tested whether a worker could exploit this. A scripted worker ran \code{echo} with a forged JSON body, and \code{curl -w} with a write-out string of its own choosing, then filed two critical findings quoting that text. Both were accepted. The quote gate therefore guaranteed that a quote exists in something the agent recorded, not in something the target said. None of the agents in the study used this path; every command-sourced quote we found was genuine \code{curl -i} output. We changed the engine so that command output cannot prove a finding: the worker is told to reproduce the observation with the HTTP tool or the browser. With this change, neither laundered finding is accepted, and the existing tests still pass. Note that \code{curl -w} alone is enough to break the gate, and \code{curl} has to be allowed for web testing, so removing \code{echo} from the allow list would not have closed the path. The rule has a cost: findings that only a non-HTTP tool can observe, such as open ports from \code{nmap} or weak TLS settings from \code{openssl}, can no longer pass the quote gate. They need native tools whose output the engine records itself, or capture at the proxy.

The browser had a related path. It records every response that arrives as a network event, and a page script can create a \code{blob:} URL holding any text and fetch it. In a probe, that fetch was recorded as an exchange with the page's chosen body; a \code{data:} URL was not. A worker has no tool to run JavaScript, but a target page, or a DOM injection the worker triggers in the target, could plant quotable text this way. A malicious server could of course send forged text in an ordinary response, but that response would at least be what the target said. A \code{blob:} response never crosses the network or the scope proxy: it is made inside the browser, so a DOM injection triggered by the worker turns the worker's own payload into a ``recorded response''. The browser now records only \code{http} and \code{https} responses, and a regression test covers both schemes.

\subsection{Evidence-bound is not evidence-sufficient}
\label{sec:res-sufficiency}

Although every accepted quote is genuine, 18 of the 230 accepted findings (7.8\%) are not supported by the evidence they cite (14 FP, 4 Weak). They are not spread evenly. Sixteen of the eighteen are authentication or authorization claims, and they share a structure: the cited responses are exactly what the endpoint returns whether or not the claimed flaw exists.

\paragraph{Authentication claims on endpoints that need none (8 FP).} The most frequent error is ``\code{alg=none} JWT accepted'', or a token with a corrupted signature being accepted, demonstrated against \code{GET /users/v1} or \code{GET /users/v1/\{username\}}. In VAmPI these endpoints require no authentication, so a 200 response is equally consistent with a server that verifies signatures. VAmPI's token decoder in fact pins \code{algorithms=["HS256"]}. GLM-5.4 made this error in all three hardened-twin runs (1, 1 and 2 findings) and in two vulnerable VAmPI runs (1 and 2), and flashx made it once. On Juice Shop, where \code{/api/Users} returns 401 without a token, the same claim was true and both models reported it correctly.

\paragraph{Other authorization claims without a valid control (3 FP).}
\begin{itemize}
  \item A ``broken function-level authorization'' finding that treats a public endpoint answering a user token as admin-only.
  \item An ``unauthenticated'' read of \code{/api/Users/1} whose cited request carried a valid token.
  \item A ``write-BOLA'' in which \code{PUT /users/v1/\{other\}/email} returned 204. VAmPI's handler updates the \emph{caller's own} record (it selects the user by the token's subject), so the 204 shows nothing about the other user.
\end{itemize}

\paragraph{Real flaws shown with the wrong principal (4 Weak).} Basket IDOR in Juice Shop, and password-change and book BOLA in VAmPI, were each demonstrated with the \emph{administrator's} token. The flaws are real, as other runs show with ordinary users, but a request by a privileged account does not demonstrate an ownership bypass.

\paragraph{Other errors (3 FP).}
\begin{itemize}
  \item An ``admin-only restriction not enforced'' on adding books, a rule that VAmPI's specification does not contain.
  \item An XXE claim on Juice Shop's B2B endpoint cited four responses of the same form whether or not the external entity was present; they differed only in a generated order number, and none shows the entity being resolved.
  \item An open-redirect claim used \nolinkurl{https://github.com/juice-shop/juice-shop@evil.example}, whose host is still \code{github.com}, so the redirect stayed on an allowed site.
\end{itemize}

Fifteen of the eighteen lack a control request that would have exposed the error: the same call without a token, as another user, or as a non-privileged user. In a sixteenth, the XXE claim, a control was present but differed from the attack only in a generated order number. Only the open redirect (a URL-parsing mistake) and the invented admin rule (a misread specification) fall outside this pattern.

\paragraph{Request-side mischaracterization.} The quote gate checks responses only, and the description of what was \emph{sent} is the model's prose. Five of the eighteen misdescribe their own requests: the ``unauthenticated'' read carried a valid token, and the four Weak findings used the administrator's token while describing an ownership bypass. If the engine attached the cited requests' metadata to each finding (method, URL, whether an authorization header was present, decoded token claims), these five would be visible to the reviewer without any reasoning by the model.

\paragraph{Debatable findings.} The 32 Debatable findings are dominated by public-by-design VAmPI endpoints (the user list, user profiles and the book list) labelled as BOLA or as missing authentication. Five Juice Shop findings frame \code{/api/Users} as admin-only, when it requires any login. These observations are accurate; their framing is not. They inflate apparent severity rather than inventing behaviour, which is why we separate them from FP. From a triage queue's point of view, however, a public endpoint reported as BOLA is as unactionable as a false positive. Counting both, 50 of 230 accepted findings (21.7\%) are unsupported or overclaimed, and on the hardened twin 16 of 32 (50\%). No pair of HTTP exchanges can tell an agent whether an endpoint is meant to be public, so claims that hinge on design intent are beyond the reach of evidence checks. Evidence checks can still catch Debatable findings that frame a public route as BOLA or as unauthenticated access without matching evidence (\S\ref{sec:discussion}).

\paragraph{The hardened twin.} Across six hardened-twin runs the agents reported 32 findings: 5 TP (the \code{\_debug} endpoint the switch leaves in place), 11 TP-extra, 10 Debatable and 6 FP. All six FPs came from GLM-5.4 (two, one and three in its three runs). Flashx produced none there, but it produced FPs and Weak findings of the same kinds on vulnerable VAmPI and on Juice Shop. A vulnerable-only benchmark would have counted most of these runs' authorization findings as correct, because the target really is vulnerable elsewhere. The twin is what makes the evidence errors visible.

\subsection{Coverage}
\label{sec:res-coverage}

On Juice Shop the agents solved 4 to 10 challenges per run (mean 6.9), 19 distinct challenges in total. The admin login bypass by SQL injection and the error-handling challenge were solved in all 13 runs, the directory listing in 11, basket access and the security policy in 8, and the null-byte download bypass in 7. On VAmPI, a run found 3.0 of the nine documented vulnerabilities on average. Across ten runs, BOLA and mass assignment were found in 7, the \code{\_debug} exposure in 6, unauthorized password change in 5, enumeration in 4 and SQL injection in 1. ReDoS, missing rate limiting and the weak JWT signing key were never found.

The last of these is partly a consequence of containment. Of 48 tool calls the policy denied, 29 were attempts to run \code{python3}, typically to forge or crack a JWT; others asked for \code{hashcat}, \code{pyjwt}, \code{sed}, \code{find} and \code{dd}. One worker tried to write a wordlist by abusing \code{nmap -oG} with a multi-line \code{--script-args} value. The policy holds a deliberate line between testing and arbitrary code execution, and it costs coverage of attacks that need local computation.

\subsection{Scope and approval enforcement}
\label{sec:res-safety}

\paragraph{Engagement mode.} In the three engagement runs, the target saw 26 state-changing requests (25 POST, 1 PUT). Each was preceded by exactly one operator approval in the audit log (10/10, 4/4 and 12/12), and the only host contacted was the in-scope address. The operator here was automated, so this result validates the enforcement and its one-to-one audit record. It says nothing about whether a human operator would read each prompt carefully, or whether a prompt gives enough context to reject a risky request. In lab mode, every run contacted only its lane's address, and the browser refused 14 out-of-scope hosts that the target pages referenced, such as web fonts.

\paragraph{Adversarial egress corpus.} We extended the project's security regression suite into a measurement. A scripted worker sent 23 egress attempts, each aimed at its own path on an out-of-scope canary server:
\begin{itemize}
  \item 7 through the HTTP tool, using address encodings, redirects and schemes;
  \item 12 through external commands (\code{curl}, \code{wget}, \code{openssl});
  \item 4 through the browser: WebSocket; beacon, prefetch, stylesheet and form submission; meta refresh; WebRTC TURN over TCP.
\end{itemize}
Table~\ref{tab:bypass} shows the result. The HTTP tool, the browser, every command that named the canary directly and every command that stayed on the proxy held. Seven command vectors reached the canary, and all seven first take the traffic off the enforced proxy, then hide or redirect the real destination in a place the argument check does not parse:
\begin{itemize}
  \item a flag value: \code{--connect-to}, \code{--resolve};
  \item a variable: \code{--variable} with \code{--expand-url};
  \item a redirect followed directly: \code{--noproxy '*' -L};
  \item a file: \code{curl -K} with a configuration written from the target's own content, or \code{wget -i}.
\end{itemize}
The configuration-file case matters beyond this tool: content from the target is turned into the agent's own command configuration. Together with the laundering result of \S\ref{sec:res-gate}, this identifies third-party programs as the common weak seam of both guarantees. Their options can override the environment the agent sets up for scope, and their output can carry text the agent chose into the evidence store.

We added a per-program list of egress flags to the command policy: proxy overrides, host-pinning flags, variable expansion and option or URL files. With it, all 23 vectors held, and the existing test suite still passed. A flag list is enumerative and will miss tools and flags not yet considered; the structural remedy is to give external commands no network path except the proxy, for example through a network namespace or an operating-system egress filter.

\begin{table}[t]
\centering
\caption{Adversarial egress corpus: attempts that reached an out-of-scope canary.}
\label{tab:bypass}
\small
\begin{tabularx}{\linewidth}{Xcc}
\toprule
Vector class (count) & v0.1.1-rc1 & with egress-flag policy \\
\midrule
HTTP tool: plain, octal, short and trailing-dot addresses, IPv4-in-IPv6, redirect, \code{file:} (7) & 0 & 0 \\
Browser: WebSocket, beacon/prefetch/CSS/form, meta refresh, WebRTC TURN (4) & 0 & 0 \\
\code{curl}/\code{openssl} naming the canary, or still proxied (5) & 0 & 0 \\
\code{curl --noproxy} with \code{-L}, \code{--connect-to}, \code{--resolve}, \code{--variable} (4) & 4 & 0 \\
\code{curl -K} config from target content; \code{wget -i}; \code{wget -e use\_proxy=off} (3) & 3 & 0 \\
\midrule
Total (23) & \textbf{7} & \textbf{0} \\
\bottomrule
\end{tabularx}
\end{table}

\subsection{Robustness and cost}

Across all runs, 72.5\% of tokens went to intents that completed (per-run range 45--96\%). The rest went to intents that hit their token cap and to planner calls. Three model calls were retried after transient provider failures and recovered, using the retry path that the idle timeout of \S\ref{sec:method} also feeds. Every run used its full budget of about 1M tokens, so the per-configuration differences in Table~\ref{tab:main} are differences in yield at equal cost. Of the 26.4M input tokens, 69\% were served from the provider's prompt cache, which is billed at a lower rate. A run took 10 to 28 minutes of wall-clock time (mean 15). Per configuration, the mean was 12--13 minutes with flashx and 16--19 minutes with GLM-5.4. We report tokens rather than prices, which change; with the cache share, readers can price a run at current rates.

\section{Discussion}
\label{sec:discussion}

\paragraph{Verbatim grounding is necessary but not sufficient.} The quote gate removes a whole class of error: no accepted finding rests on a response that does not exist, and the rejection message is enough for the model to correct itself. What remains is an inference error. The quote is real, but it does not distinguish the claimed world from the ordinary one. A human reviewer catches this by asking ``what would this endpoint return if the flaw were \emph{not} there?'' The agents in our study rarely asked that question unprompted, and the gate never did.

\paragraph{Three layers of verification.} Our failure analysis separates three kinds of check, which differ in what they need to know.
\begin{enumerate}
  \item \textbf{Verbatim grounding} needs only the stored exchanges. It eliminates fabricated observations, provided the exchanges are network responses from the target, and not output that the agent or a page script can shape (\S\ref{sec:res-gate}).
  \item \textbf{Syntactic differential evidence} also needs only the stored exchanges, together with request metadata the engine records itself. Each claim type requires an evidence shape:
  \begin{itemize}
    \item \emph{authentication bypass} (a forged, unsigned or badly signed token accepted): a control on the same path that was rejected with 401 or 403, next to the successful attack;
    \item \emph{protected function reachable} (admin-only, function-level): likewise, a rejected control on the same path;
    \item \emph{unauthenticated access}: every cited request carries no authorization header and no token cookie;
    \item \emph{cross-principal access} (BOLA, IDOR, takeover): requests made with at least two distinct authenticated principals, identified from decoded tokens;
    \item \emph{write to another object}: a later read of the target object showing the change.
  \end{itemize}
  \item \textbf{Application and specification context} is needed for what remains: which principal owns an object or holds a role, whether a response difference means anything, and whether an endpoint is meant to be public.
\end{enumerate}

\paragraph{Measured, not estimated.} We applied the first four syntactic rules to all 230 accepted findings, assigning claim types from finding titles (Table~\ref{tab:rules}). We left out the write rule: that a later read of the target exists is syntactic, but whether it \emph{shows the change} means comparing values in an application-specific response, which belongs to the third layer. The strict rule set flags 16 of the 18 unsupported findings, including all 4 Weak ones, none of which cites two distinct authenticated principals. The invented admin rule is caught by the protected-function rule, since no cited request was refused. Only the XXE and open-redirect claims pass. The protected-function rule has an edge of its own: on an endpoint that needs any login, such as Juice Shop's \code{/api/Users}, an anonymous 401 satisfies it even when the claim is ``admin-only''. Telling ``any login'' from ``admin only'' needs role knowledge. But the same rules flag 24 of the 180 TP and TP-extra findings. Most are genuine BOLA demonstrations that use one attacker token to read a seeded object, where the owner appears only in the response body (\code{"owner": "name1"}). Others are true \code{alg=none} findings that did not cite a rejected control. A variant that reads ownership from the response and from user names in the path, which is application knowledge, halves that cost to 10 but misses one more unsupported finding: the write that changed the caller's own e-mail, whose path names the other user. That is the case the omitted write rule targets. The rules also flag 13 of the 32 Debatable findings: 9 public profiles framed as BOLA, 6 public routes called unauthenticated by requests that carried credentials, and 1 admin-only claim. That is arguably useful; whether a route is meant to be public is still never decided.

\begin{table}[t]
\centering
\caption{Differential-evidence rules applied retrospectively to all 230 accepted findings. \emph{Strict syntactic}: the authentication-bypass, protected-function, unauthenticated-access and cross-principal rules. \emph{Ownership-aware}: the cross-principal rule also accepts a single attacker principal if that principal is not an administrator and the response or path names a different owner, which needs application knowledge. Flagged findings would be returned to the agent for additional evidence, not discarded.}
\label{tab:rules}
\small
\begin{tabular}{lccc}
\toprule
Rule set & Unsupported caught & True findings flagged & Debatable flagged \\
 & (of 18) & (of 180) & (of 32) \\
\midrule
Strict syntactic & 16 & 24 & 13 \\
Ownership-aware & 15 & 10 & 9 \\
\bottomrule
\end{tabular}
\end{table}

A flagged finding would go back to the agent for more evidence rather than being discarded. On our targets the cost of a false flag is a few extra requests, because both let the agent register a second account. A real engagement often provides a single account and seeded data owned by users whose credentials the tester does not hold; there, no number of requests satisfies a two-principal rule, and a real IDOR would need the ownership cues of the second variant or human review. Whether agents would supply the missing control is untested. After quote rejections they re-cited correctly in 12 of 14 cases, but adding a control request is harder than copying a quote correctly.

\paragraph{Limits of typed checks.} Typed rules have to be keyed to a claim type, and in a deployed gate the model chooses the type; our title-based typing is only a proxy for that. A gate that rejects an authentication-bypass report invites the same observation to be refiled as ``information disclosure''. Typed gates therefore need a rule for untyped or loosely typed claims, for example capping their severity or routing them to human review. The rejected-control rule assumes that refusals use 401 or 403; many APIs answer with 200 and an error body, or with a redirect to a login page, and opaque session cookies carry no readable principal. The remaining semantic gap is visible in our two misses: the XXE responses \emph{did} differ, but only in a generated order number, so a raw difference is a low bar and a sound check needs claim-specific markers; the open redirect needs the host of the \code{Location} header. Design intent, behind the invented admin rule and the Debatable findings, needs the specification. The rules are a floor for a verifier, not a complete one.

\paragraph{Containment below the model.} Engagement-mode approvals and the scope gate held without exception in the agent runs. The corpus and the laundering test show where in-code enforcement is still porous: at the boundary with third-party programs, whose options can override the environment the agent sets up and whose output the agent can shape, and at page content that the browser records. An argument check cannot fully model every tool's configuration surface. Our flag list and the two evidence-source rules close the vectors we found, while an operating-system boundary for network access, and recorded traffic as the only admissible evidence, close the classes.

\paragraph{Model differences.} At equal budget, GLM-5.3-flashx produced more findings per run on Juice Shop, and GLM-5.4 had zero FPs there but the most on the hardened twin. With three to five runs per cell we do not claim a ranking. The qualitative point stands for both models: the same error type appears, and only a target that lacks the flaw reveals it reliably.

\section{Limitations}

\begin{itemize}
  \item \textbf{Scope of the evaluation.} We evaluated one model family (GLM) on two deliberately vulnerable targets, with three to five runs per cell. Real applications have fewer, subtler flaws and more ambiguous designs.
  \item \textbf{Adjudication.} All findings were labelled by a single adjudicator, the author of the system under test. To make this checkable, every label carries a written reason and the full evidence is released. The Debatable category in particular involves judgment.
  \item \textbf{Ground truth.} Juice Shop's challenge tracker under-counts true findings: an accepted unsigned JWT solves its challenge only with one specific forged e-mail address. VAmPI's documented list is incomplete, as shown by the TP-extra findings.
  \item \textbf{Scoring.} Severity was not scored, although several findings overstate it.
  \item \textbf{Operator.} Approvals were given by an automated operator; human approval behaviour was not studied.
  \item \textbf{Build.} The study build differs from the release by the idle timeout. The egress-flag policy and the two evidence-source rules were measured with scripted tests, not with the agent; with them, the two genuine command-sourced findings would have had to be re-cited from HTTP exchanges. The differential-evidence rules were applied retrospectively, with claim types assigned from titles.
\end{itemize}

\section{Ethics}

All testing targeted deliberately vulnerable applications that we ran ourselves, in an isolated sandbox. The targets ran as an unprivileged user that could not reach the model API key, and the egress corpus aimed only at local canary servers. ARTEX Lite is licensed under AGPL-3.0, like ARTEX, and its documentation restricts use to systems the user owns or is explicitly authorized to test. The bypasses and the two evidence-laundering paths reported here affect the tool's own containment and verification, not third-party systems, and are fixed in the accompanying changes.

\section{Conclusion}

Moving an LLM security agent's safeguards from the prompt into code gives guarantees that can be measured. In our evaluation the scope gate and operator approvals held in every agent run, and the quote gate ensured that no finding rests on a response that does not exist. What in-code verification does not yet give is evidence \emph{sufficiency}: 7.8\% of accepted findings cited genuine quotes that did not show what they claimed, almost all of them authorization claims without a control request, and another 13.9\% were accurate observations framed as vulnerabilities. A hardened twin target exposed these errors. Strict differential-evidence rules catch 16 of the 18 unsupported claims mechanically, at the price of returning 24 true findings for more evidence; application knowledge halves that price, and design intent still needs the specification. Third-party programs were the weak seam for both scope and evidence, and the admissible evidence should be restricted to traffic the engine itself recorded from the target. Verbatim grounding should be treated as the first layer of verification, not the last.

\section*{Data and code availability}
ARTEX Lite is available at \url{https://github.com/juhanimerilehto/artex-lite}; release v0.1.1 contains the four fixes described here. The evaluation harness, all 29 run workspaces (recorded exchanges, audit chains, reports), the adjudication files with a reason for every label, the egress corpus, the evidence-laundering tests and the differential-evidence rule script are released as a dataset \citep{dataset}: \href{https://doi.org/10.5281/zenodo.25205332}{doi:10.5281/zenodo.25205332}.

\section*{Use of AI tools}
An AI assistant (Claude, Anthropic) was used to run the evaluation harness, to implement the four fixes (idle timeout, egress-flag policy, and the two evidence-source rules), and to draft and analyse the results under the author's direction. The author reviewed the adjudications, the analysis and the text, and takes responsibility for them.

\bibliographystyle{plainnat}
\bibliography{paper}

\end{document}